# Microwave Inactivation of Respiratory Viruses: An Overall Assessment

Gaspare Galati, Gabriele Pavan

*Department of Electronic Engineerig, Tor Vergata University of Rome*
*and CNIT (Italian Interuniversity Consortium for Telecommunications), Research Unit of Rome*
Via del Politecnico, 1 – 00133 Rome, Italy

gaspare.galati@uniroma2.it
ORCID: 0000-0003-1805-4640

gabriele.pavan@uniroma2.it
ORCID: 0000-0002-5318-7265

***Abstract*—The possibility of inactivating airborne respiratory viruses (such as H1N1 and H3N2, followed by the much more damaging SARS-CoV-2), has created a significant interest. The early papers (2009) by Taiwan University assumed a Structure Resonant Energy Transfer (SRET) from microwaves to acoustic waves, thus allegedly creating a Confined Acoustic Vibration (CAV) within the virus, able to damaging its structure.**

**In this paper it is shown that these effects are very rare, and the key point is that electromagnetic field levels capable of inactivation of viruses are orders of the magnitude above the human-safe levels. Finally, suggestions for future investigations are presented.**

## 1. Introduction

A debate on a proposed microwave-based airborne virus inactivation started after some works by Taiwan University researchers (2009-2022) [1-5], subsequently revisited in Italy in 2023-2026 [6-13]. These papers invoke a Structure Resonance Energy Transfer, or SRET, by 1:1 photon-to-phonon conversion, causing a Confined Acoustic Vibration, or CAV, with selective excitation of virus-specific mechanical resonances. The alleger result is a nonthermal microwave inactivation of airborne viruses by the damaging of their envelope/capsid.

In short, in these articles it is supposed that human-safe microwave irradiation excites a virus-specific vibration strong enough to damage its capsid or envelope. However, the conversion of an electromagnetic (microwave) signal into a specific mechanical excitation is not established directly by experimental observations: some results are limited to percentages of virus inactivation, generally about 1-log (i.e. a 90% inactivation) while virucidal disinfection requires 4-log (99.99%) or more, as in the European Norm EN 14476.

Microwave absorption in water and in bulk, organic media does not ordinarily produce a single phonon at the microwave frequency (whose wavelength is comparable to the size of the virion): rather, the absorbed energy is redistributed among many thermal phonons. The limitations of interpreting measured microwave absorption spectra as evidence for single-phonon conversion are discussed in [14,15].

The review [10] of microwave irradiation for airborne virus inactivation with proposed selective mechanisms is analyzed in [14], section 3.3, pages 6 and 7. The key point is that a measured response to microwave irradiation is not, by itself, evidence of single-photon/single-phonon conversion.

The rest of this paper attempts to answer the questions about : the approach to model a virus as a mechanically-homogeneous, elastic sphere aimed to estimate its resonant frequencies by the Lamb’s theory (section 2); the power of the microwave fields aimed to non-thermal inactivation of viruses and the related safety issues (section 3); the alleged conversion of a single microwave photon into a single phonon within a virus (section 4); and finally, the - seldom considered - effect of the surrounding water in the droplet/aerosol (section 5). Some ensuing remarks and recommendations close the work (section 6).

## 2. On the virus model

Viruses are made up by nanoparticles (virions) with complex structure: helical, icosahedral, …, [16]. Basically, a nucleic acid genome (either DNA or RNA, never both) is wrapped inside a protective protein coat (capsid), with some viruses also carrying an outer lipid envelope. Most virions are submicroscopic (roughly 20 - 200 *nm* in diameter).

The physical model for airborne respiratory viruses as proposed in the early literature about SRET/CAV [1-5], as well as in the ensuing papers written during and after the COVID-19 pandemia [6-13,17] is based on a homogeneous elastic sphere of diameter $D$ (Lamb model, [18]). However, airborne viruses, such as the Influenza A and SARS-Cov-2 ones, show a much more complicated architecture [16,19-21], where the Lamb’s model hardly applies.

A more reasonable modelling, (unfortunately - to the best of our knowledge - never developed nor used for predictions in the open literature), is proposed in [22] from which we quote: *“... we have examined two models for a spherical virus particle, a liquid drop model and an elastic sphere model ... An even better model might be the one in which the particle has a liquid core (DNA or RNA) surrounded by an elastic outer shell, the capsid”.* The analysis in [22] yields an estimate for the lowest vibrational frequency in the range of a few *GHz* for particles with a size of about 100 *nm*.

In this work we are only interested in the *orders of magnitude* of the field intensity and force which are theoretically needed for viruses inactivation by damage of their envelope, hence we use the rough damped mass-spring model (Figure 1) resulting from previous papers, as detailed in Appendix B of [14].

In a damped mass-spring system (Figure 1), the movement along the direction $x$ due to the external force $F_a(t)$ is regulated by the well-known differential equation:

$$m\frac{d^2x(t)}{dt^2} + c\frac{dx(t)}{dt} + k \cdot x(t) = F_a(t) \qquad (1)$$

Eq. (1) is used to model the deformation of the virion along the direction $x$. The parameter $m$ is the *equivalent mass* of the virion, $k$ the *stiffness* [*N/m*] of the spring and $c$ the *damping* coefficient [*N·s/m*]. With a microwave e.m. stimulus $E(t) = E_0 cos(\omega t)$, along $x$, the force is $F_a(t) = q \cdot E(t)$, being $q$ the equivalent charge of the virion and $E_0$ the incident field amplitude.

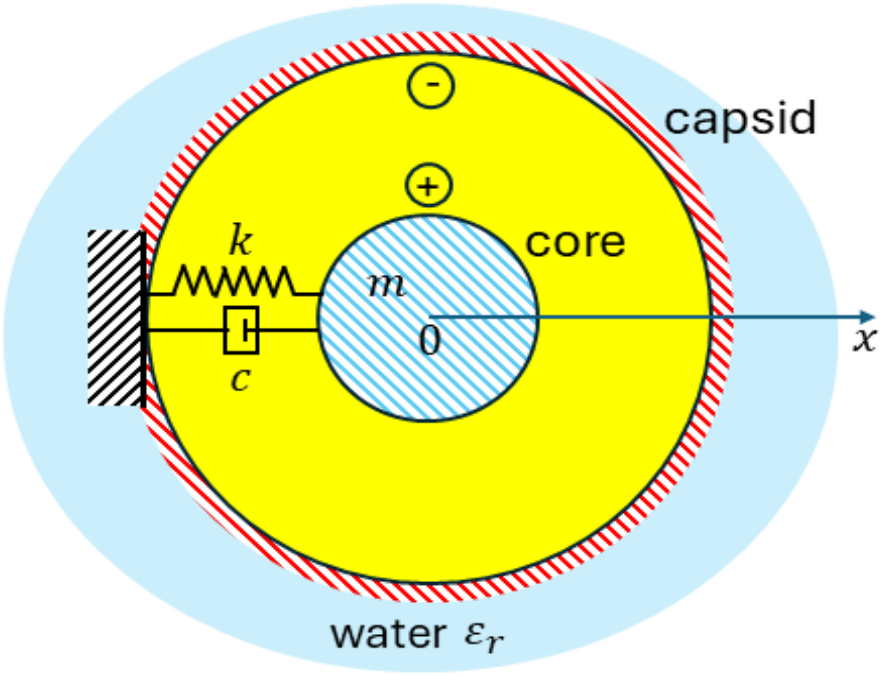

*Figure 1. A dynamic model of a virion in liquid water with relative permittivity $\varepsilon_r$ (from* [14]*).*

The solution of Eq. (1) results (Appendix B of [14]):

$$x(t) = qE_0A(\omega)cos\{\omega t + \theta(\omega)\} \tag{2}$$

where $A(\omega)$ and $\theta(\omega)$ are the amplitude and the phase of the frequency response of the system, normally expressed in terms of three parameters: the undamped resonance frequency: $\omega_0 = \sqrt{\frac{k}{m}}$, the damping ratio: $\zeta = \frac{c}{2\sqrt{k \cdot m}} = \frac{c}{2m\omega_0}$ and the quality factor of the resonator: $Q = \frac{1}{2\zeta}$.

At the resonance frequency $\omega_0$, it results [14]:

$$A(\omega_0) = \frac{1}{2\zeta k} = \frac{Q}{k} \tag{3}$$

Summing up, the parameters $D$, $m$ and $q$ depend on the physical properties of the virus, while $k$ and $c$ describe the mechanical (vibrational) property at the resonance frequency.

At the inception of COVID-19 (early 2020), in USA, the Air Force Research Laboratory (AFRL) scientists, by a Molecular Dynamics (MD) simulator [23,24], explored the effects of electric field orientations on spike proteins of SARS COV-2 virions (a very different model than the previously proposed viral shell-core dipole one).

In 2024, a much more realistic (and complicated) model for the charge distribution of a SARS COV-2 virion is described in [25]. In this model, the charge distribution is uneven and is related to the main components of the virus, i.e., RNA, nucleocapsid proteins (N), membrane phospholipids (P), membrane proteins (E and M), and surface spike proteins (S), with the characteristic receptor-binding domain (RBD) and stalk (St) mostly covering the main functional subunits of the spike proteins, S1 and S2. Using such a model, the total charge of the SARS COV-2 virus is estimated to be equal to $4650\ e^-$, and many resonant frequencies result.

## 3. On the intensity $E_0$ able to virus inactivation

In [19] and [21], using an Atomic Force Microscopy (AFM), the mechanical force on virions and capsids can be controlled well enough to determine the stiffness and the force able to the breakage.

From [19] we quote: *"There was an initial reversible linear regime that persisted up to indentations varying between 20 % and 30 % of the diameter and applied forces of 0.6 to 1.0 nN; it was followed by a steep drop in force that is associated with irreversible deformation"*.

In this frame we may assume that a damaging of the envelope, with inactivation, starts at a mean-square force level of about 1 $nN$ [19,21], with a deformation of about $\Delta x = \alpha D$ ($\alpha < 1$).

Given the complexity of viruses [16,21] and their varying geometric, mechanical and electrical properties, the following assessment should be considered as an attempt to define an order of magnitude for the force required to break a virus.

From Eqs. (2) and (3), at the resonance frequency, we can write: $\Delta x = \alpha D = \frac{Q}{k} qE_0$ and derive the e.m. field intensity:

$$E_0 = \frac{\alpha}{Q} \cdot \frac{Dk}{q} \qquad [V/m] \tag{4}$$

Table 2 of [21] reports, for a wide range of viruses, the main mechanical properties determined by AFM. Considering the limitations indicated in the table's caption notes, the values of the stiffness $k$ are generally bounded below by 1 *N/m*. Supposing a mean diameter $D = 100$ *nm*, $q \cong 5000\ e^-$ [24] (i.e. $q \cong 0.8 \cdot 10^{-15}$ *C*), $k \cong 1$ *N/m*, $Q = 4$ and $\alpha = 1/4$ ($\alpha/Q = 1/16$), from Eq. (4) it results an intensity of the very large order of $E_0 \approx 10^7$ *V/m*. Increasing $\alpha = 1/3$ and $Q = 6$ ($\alpha/Q = 1/18$), the intensity remains of the same order of magnitude. Multiplying $E_0 \approx 10^7$ *V/m* for $q \cong 0.8 \cdot 10^{-15}$ *C*, we obtain a force $F \cong 8 \cdot 10^{-9}$ *N*, i.e. of the order of *nN*.

In [3], for the H3N2 virus a resonance frequency $f_0 = 8.2$ *GHz* was measured and an equivalent mass of 14.5 *MDa* (i.e. $2.41 \cdot 10^{-20}$ *kg*) considered. With these values, the stiffness $k = (2\pi f_0)^2 m$ results equal to 64 *N/m*, an unrealistic value compared with the ones of Table 2 of [21].

## 4. On the microwave conversion photon/phonon

From a quantum-mechanics viewpoint, in [1-5] the SRET is attributed to some alleged conversion 1:1 of an e.m. photon at microwave frequency into an equal energy phonon within a viral structure. This is not strictly prohibited by any physical law, but it is an extremely rare event. According to the Bose Einstein statistics, the vibrational modes of a virion are heavily populated by thermal phonons, making it very improbable for microwave photons to couple 1:1 with a mechanical mode; at room temperature the ratio between microwave energy and thermal energy is about one thousand at 6 GHz, and about 1.3 thousand at 8 GHz. This is why single-photon experiments at microwave use carefully engineered systems and *cryogenic* temperatures (order of mK).

The mechanical modes of a virion, unlike those of some crystals and of some engineered metamaterials, show a very weak coupling with the electromagnetic modes. In general, scattering, heating and energy transfer with the environment are expected to decidedly dominate over one-photon/one-phonon conversion events.

## 5. On the effect of water surrounding airborne viruses

It is well known (Zhdanov, [26]) that spherical enveloped *influenza* and COVID 19 viruses are about 100 $nm$ in diameter while the size of droplets carrying such viruses is generally about 0.2-20 $\mu m$ or larger (up to 100 $\mu m$ when produced by sneezing). The inhaled virion may infect a cell before the evaporation of the surrounding liquid (about 95%, water) or after. The evaporation rate is largely variable, depending on temperature and humidity.

Unbelievably, all computations we found in the literature on SRET and CAV (and the related, nonthermal microwave inactivation means) ignore the former case and only deal with ideally *“naked”* viruses modelled as homogeneous, elastic spheres. However, the layer of surrounding liquid greatly modifies the effect of the incoming microwave field on the mechanical viral structure. The computation is easy in the relevant cases of

(a) droplets much smaller than the e.m. wavelength, and

(b) equivalence of the surrounding liquid to water at a given temperature.

In both cases the problem at hand can be solved by the Maxwell’s equations in the electrostatic limit which permit to compute the field within a homogeneous dielectric sphere immersed in a uniform external electric field. Let us assume the relative permittivity of the surrounding air equal to the unit and use the following notations: $D_w$ the diameter of the water sphere; $f$ the frequency of the incident electromagnetic wave; $E_0$ the incident electric field amplitude, in *V/m*; $\varepsilon_r(f) = \varepsilon_r' - j\varepsilon_r''$ the complex relative permittivity of water at room temperature and at the frequency $f$.

The resulting magnitude of the electric field inside the water sphere (in the quasi-static limit, independent of the diameter of the sphere) is:

$$E_{int} = \frac{3E_0}{\sqrt{(\varepsilon_r' + 2)^2 + (\varepsilon_r'')^2}}$$

At 8 *GHz*, atmospheric pressure and 25 °C, for pure water $\varepsilon_r \cong 67.71 - j25.68$, hence, the field inside the water sphere surrounded by air is about 0.04 times the field outside, i.e. has a reduction factor of 24.8 or, in logarithmic scale, 28 *dB*.

This result depends weakly on the frequency, as shown in the following Table.

| Frequency (GHz) | $E_{int}/E_0$ (%) | Attenuation (dB) |
| --- | --- | --- |
| 5 | 3.85 | 28.91 |
| 8 | 4.04 | 27.87 |
| 10 | 4.2 | 27.53 |

One can conclude that at the frequencies generally considered for the alleged inactivation by SRET/CAV (e.g. from 1 to 12 *GHz*: the attenuation drops to 25.4 *dB* at 20 *GHz*) the microwave field is attenuated by 28 *dB* ($+/-$ 1 *dB*.

Note that the attenuation is due to dielectric shielding, hence, it does not depend on the diameter of the droplet/aerosol (when remaining in the quasi-static limit): the field reduction persists even when the sphere diameter is orders of magnitude smaller than the wavelength. Also, the attenuation depends weakly on the presence of salts within the water: for instance, in Mediterranean-sea water it increases from 4.037%, pure water, to 4.137% (a variation of the order of 0.2 *dB*). Considering that about 95% of respiratory droplets is water, all the above results may be applied when an inaccuracy of 1 *dB* is accepted.

Such a strong attenuation makes it very different (by the order of 28 *dB*) the effect of microwave irradiation on a *“isolated”* virus *versus* a virus in droplet/aerosol. Airborne respiratory viruses start traveling within water droplets until evaporation makes then *“isolated”*, i.e. without a water envelope (a *“naked”* virus, in virology, is one without a lipid envelope). Evaporation mostly depends on relative humidity and temperature of the air, [27], [28].

A well-established physical relationship between the initial diameter of a water droplet and its evaporation time is known as the $D^2$ law of droplet evaporation: under typical indoor environmental conditions, the evaporation time is approximately proportional to the square of the initial droplet diameter. At 20 °C and 50% relative humidity, micrometre-sized droplets lose most of their water within milliseconds while droplets of tens of micrometres evaporate on a timescale of fractions of a second to several seconds.

Anyway, the most important point for the present analysis is that respiratory droplets generally leave residual particles containing salts and organic material over the infectious virions, [29]. Hence, evaporation does not permit treating airborne viruses as isolated virions in free space: the dielectric properties of the surrounding residuals play an important part of the electromagnetic problem. In fact, after most of the water has evaporated, the virion may remain embedded in a protein or mucin matrix, associated with salt crystals and/or biological material, surrounded by a concentrated hygroscopic solution and/or associated with other virions. Shortly said, evaporation changes the physical composition of the particle. Hence, the relevant electromagnetic problem is different for the “fresh” *versus* the “aged” respiratory aerosols: an exact calculation would require the knowledge of complex permittivity, water content, morphology and internal distribution of the biological and of the inorganic constituents.

## 6. Concluding Remarks

The ending consideration in Sect. 5 should clarify, adding more details to the criticisms in [14,15], the strong limitations of the widely used model of respiratory viruses as homogeneous elastic spheres with a symmetrical distribution of charges, and suggest the need for scientific analyses and experiments about the nonthermal microwave effects on viruses.

More important from the practical side, the above analysis of the power levels (Sect. 3) shows very limited evidence about an effective microwave inactivation of airborne viruses compatible with the presence of personnel, also considering the marginal, but real, fact that the microwave power levels for the inactivation of viruses within a droplet (or aerosol) shall be about 28 dB (Sect. 5) above those proposed in the literature, e.g. ncreasing from 6V/m to about 140 V/m.

Studies in the USA [30-34] confirm that the power levels at which airborne virus inactivation is possible are orders of magnitude above the ones safe for personnel. On the other side of the Atlantic Ocean, most authors of the papers by the Italian group[6-13] are employees of the ELT Group, the manufacturer of microwave virus-inactivation devices, or are in the Board (or in the Advisory Board) of the company E4life (https://www.e4.life/en/) commercializing these devices. This situation does not indicate *per se* neither scientific fraud nor publication misconduct but calls for a validation by independent laboratories. Lacking clearly independent replications at 6 *V/m*, the evidential weight of the claimed, human-safe 90% inactivation of airborne viruses remains very limited.

Summing up, rigorous independent demonstrations of reliable inactivation of airborne viruses complying with the electromagnetic exposure requirements will be strictly needed before this technology can be seriously considered for its use in occupied environments and possibly labelled by the Italian Ministry for Health as *“Presidio Medico Chirurgico”*, PMC (according to the European Union Regulation 528/2012).

*Funding.* No external funding applies to this work.

*Conflict of Interest.* The Authors declare the absence of any conflict of interest and of competing interests.